\documentclass[aps,prl,reprint,floatfix,superscriptaddress,preprintnumbers,amsmath,amssymb]{revtex4-2}
\usepackage{graphicx}
\usepackage{dcolumn}
\usepackage{bm}
\usepackage[shrink=30]{microtype}
\usepackage[hidelinks]{hyperref}
\usepackage{xcolor}

\newcommand{\letterheading}[1]{\par\indent\phantomsection
  \addcontentsline{toc}{section}{#1}\textit{#1}---\ignorespaces}
\hypersetup{pdftitle={A 4D Chern-Simons Boundary Term for Courant-Hilbert Deformations}}

\newcommand{\Tr}{\operatorname{Tr}}
\newcommand{\CS}{\operatorname{CS}}
\newcommand{\dd}{\mathrm{d}}
\newcommand{\cF}{\mathcal F}
\newcommand{\J}{\mathfrak J}
\newcommand{\BC}{\mathrm{BC}}
\newcommand{\Cp}{\mathcal C^{\partial}}
\newcommand{\TT}{T\bar T}

\begin{document}
\preprint{KUNS-3143, STUPP-26-311}
\title{A 4D Chern--Simons Boundary Term for Courant--Hilbert Deformations}

\author{Jojiro Totsuka}
\affiliation{Department of Physics, Kyoto University,
Kitashirakawa, Kyoto 606-8502, Japan}
\author{Kentaroh Yoshida}
\affiliation{Graduate School of Science and Engineering, Saitama University,
255 Shimo-Okubo, Sakura-ku, Saitama 338-8570, Japan}


\begin{abstract}
We formulate Courant--Hilbert (CH) deformations of the 2D principal chiral model within 4D Chern--Simons theory by introducing a boundary term associated with the two zeros of the meromorphic one-form $\omega$. Unlike 2D constructions where they are supplied as inputs, the current relation, the CH deformation equation, and the stress-tensor trace correction all emerge directly from the 4D variational principle and bulk flatness.

\end{abstract}
\maketitle

\letterheading{Introduction}
Integrability in 2D field theories relies on a flat connection parametrized by a spectral parameter, which packages nonlinear equations of motion into a zero-curvature condition. The 4D Chern--Simons (CS) theory geometrizes this spectral parameter as a holomorphic coordinate on an auxiliary Riemann surface~\cite{Costello:2019tri}, reducing 4D gauge-theory dynamics to 2D field theories upon integrating over the surface~\cite{Delduc:2019whp}. However, realizing stress-tensor-driven deformations directly within 4D CS theory requires new ingredients.

The Courant--Hilbert (CH) deformations of the principal chiral model (PCM)~\cite{Babaei-Aghbolagh:2025hlm,Fukushima:2025tlj} encompass $T\bar{T}$~\cite{SmirnovZamolodchikov:2016,Cavaglia:2016} and root-$T\bar{T}$ deformations~\cite{Rodriguez:2021root,Babaei-Aghbolagh:2022NLED,Ferko:2022root,Babaei-Aghbolagh:2022ModMax,Tempo:2022root,Borsato:2022root}. In this framework, the Lax connection involves two currents whose relation is fixed by the 2D Lagrangian~\cite{Babaei-Aghbolagh:2025hlm,Fukushima:2025tlj}. Remarkably, to recover the modified Lagrangian, it is necessary to add the trace of the two-dimensional stress tensor~\cite{Fukushima:2025tlj,Sakamoto:2025TT,Fukushima:2026YB}. This leaves a key question: how does the 4D formulation derive this trace correction while enforcing the current relation and preserving bulk flatness?

In this Letter, we resolve this problem by introducing a boundary term into the 4D CS theory, built from the data localized at two zeros of a meromorphic one-form. Unlike previous approaches, where the current relation and the stress-tensor trace correction are supplied as 2D inputs, our boundary term derives both directly from the 4D variational principle, together with the CH deformation equation itself. We show that, in order to maintain the flatness of the bulk, the function defining this term must satisfy the CH deformation equation. Furthermore, the relationship between the two currents is determined through independent variations.
Upon reduction to 2D, this function directly yields the 2D deformed Lagrangian, providing a unified 4D formulation for CH deformations. 

\letterheading{4D CS with a boundary term}
Consider 4D CS theory on $X:=\Sigma\times\mathbb{C}P^1$. We use light-cone
coordinates $x^\pm$ on Minkowski spacetime $\Sigma$, with metric
$ds^2=-4\dd x^+\dd x^-$, and a complex coordinate $z$ on $\mathbb{C}P^1$.
The action is
\begin{align}
 S_{\rm CS}[A] &:= \frac{i}{4\pi}\int_X\omega\wedge\CS(A), 
 \label{eq:bare}  \\ 
\CS(A) &:= \Tr(A\wedge\dd A+\tfrac23 A\wedge A\wedge A),  
\end{align}
where $A$ takes values in the Lie algebra $\mathfrak g^{\mathbb C}$
of the complexified gauge group $G^{\mathbb C}$, and $\Tr$ denotes the trace
in a finite-dimensional representation. The meromorphic one-form $\omega$
on $\mathbb{C}P^1$ specifies the seed theory. For the PCM we take 
\begin{equation}
 \omega:=\frac{1-z^2}{z^2}\,\dd z\,.
 \label{eq:omega}
\end{equation}
This form has simple zeros at $z=\pm1$ and double poles at $z=0,\infty$. Since $\omega$ is proportional to $\dd z$, only the components
$A_{\bar z}$ and $A_\pm$ contribute to $\omega\wedge\CS(A)$.

A formal gauge transformation gives a connection $L$ with $L_{\bar z}=0$, 
\begin{align}
 L&:=L_+\dd x^++L_-\dd x^-,\\
L_\pm&:=\hat g^{-1}A_\pm\hat g+\hat g^{-1}\partial_\pm\hat g .
 \label{eq:dress}
\end{align}
Here $\hat g:X\to G^{\mathbb C}$ is smooth. The condition
$L_{\bar z}=0$ requires
\begin{equation}
 A_{\bar z}=-(\partial_{\bar z}\hat g)\hat g^{-1}.
 \label{eq:ghat}
\end{equation}

Varying $S_{\rm CS}$ with respect to $A$ gives the bulk equation of motion 
\begin{equation}
 \omega\wedge F(A)=0, \qquad F(A):=\dd A+A\wedge A\label{eq:bulk eom}
\end{equation}
and the boundary equation 
\begin{equation}
 \delta\Theta_{\rm CS}:=-\frac{i}{4\pi}\int_X\omega\wedge\dd\Tr(A\wedge\delta A)=0. \label{eq:bare-boundary}
\end{equation}
Here $\delta\Theta_{\rm CS}$ denotes the boundary contribution to $\delta S_{\rm CS}$. We take $\delta A$ in the same space of one-forms as $A$. The integral must vanish for every such variation. Its integrand may have poles without spoiling integrability. 

Consider first the $(\bar z,\pm)$ components of the bulk equation,
\begin{equation}
 \omega\wedge F_{\bar z\pm}(A)=0.
 \label{eq:mixed-bulk}
\end{equation}
Here $F_{\bar z\pm}(A):=(\partial_{\bar z}A_\pm-\partial_\pm A_{\bar z}
+[A_{\bar z},A_\pm])\,\dd\bar z\wedge\dd x^\pm$ for each choice of sign. By gauge covariance, $F_{\bar z\pm}(L)=\hat g^{-1}F_{\bar z\pm}(A)\hat g$.
Since $L_{\bar z}=0$, only the $\bar z$-derivative of $L_\pm$ remains, so the component equations~\eqref{eq:mixed-bulk} reduce to
\begin{equation}
 \omega\wedge\dd\bar z\wedge\partial_{\bar z}L = 0.
 \label{eq:mixed}
\end{equation}
Since $\omega$ has simple zeros at $z=\pm1$, the bulk equation for $L$~\eqref{eq:mixed} allows
$L_\pm$ to have simple poles there. 

We identify $L$ with the Lax connection of the 2D model and use the CH ansatz~\cite{Fukushima:2025tlj} 
\begin{equation}
 L_\pm(z)=I_\pm+\frac{j_\pm\pm z\J_\pm}{1-z^2}, 
 \label{eq:ansatz}
\end{equation}
where $I_\pm$, $j_\pm$, and $\J_\pm$ are Lie-algebra-valued fields on $\Sigma$. 

We impose the spectral boundary condition
\[
\left.L_\pm\right|_{z=\infty}=0,
\] 
which sets $I_\pm=0$ in the ansatz~\eqref{eq:ansatz}. The Lax connection then takes the form
\begin{equation}
 L_\pm(z)=\frac{j_\pm\pm z\J_\pm}{1-z^2}.
 \label{eq:Lax}
\end{equation} 
At infinity, the gauge transformation~\eqref{eq:dress} gives
\[
\left.A_\pm\right|_{z=\infty}=-(\partial_\pm g_\infty)g_\infty^{-1},
\] 
\nocite{Benini:2020skc,future}
where $g_\infty:=\left.\hat g\right|_{z=\infty}$. The residual gauge freedom allows us to choose $g_\infty=1$~\cite{note:residual-gauge}, so
\begin{equation}
\left.A_\pm\right|_{z=\infty} = 0. 
\label{bc1}
\end{equation}
At the other pole of $\omega$, we impose
\begin{equation}
\left.A_\pm\right|_{z=0}=0.
\label{bc2}
\end{equation}
Since $L_\pm(0)=j_\pm$, the gauge transformation~\eqref{eq:dress} gives
\begin{equation}
 j_\pm=g_0^{-1}\partial_\pm g_0,
 \label{eq:maurer-cartan-current}
\end{equation}
where $g_0:=\left.\hat g\right|_{z=0}$.

The boundary conditions leave $\J_\pm$ undetermined. The $(+,-)$ component of the bulk equation~\eqref{eq:bulk eom} gives \mbox{$F_{+-}(L)=0$}. Substituting the Lax connection~\eqref{eq:Lax} and using the Maurer--Cartan identity for the current~\eqref{eq:maurer-cartan-current} yields
\begin{align}
 \partial_{\mu}\J^{\mu} &= 0, \label{cond1}\\
 [\J_+,j_-] &= [j_+,\J_-], \label{cond2}\\
 [\J_+,\J_-] &= [j_+,j_-]. \label{cond3}
\end{align} 
The first condition~\eqref{cond1} expresses conservation of $\J_\mu$. 

Following \cite{Fukushima:2025tlj}, we represent the current $\J_{\mu}$ by
\begin{equation}
 \J_{\mu} =  2 f_1(x_1,x_2) j_{\mu} +  4 f_2(x_1,x_2) j_{\nu}\Tr(j^{\nu}j_{\mu}).
\end{equation}
Here $x_1$ and $x_2$ are independent Lorentz scalars, 
\begin{align}
 x_1&:=\Tr(j^\mu j_\mu),\label{eq:x1}\\
 x_2&:=\Tr(j^\mu j_\nu)\Tr(j^\nu j_\mu),\label{eq:x2}
\end{align}
and $f_1$ and $f_2$ are scalar functions of these invariants. This form of $\J_{\mu}$ satisfies the relation~\eqref{cond2}. 

For a function $\cF(x_1,x_2)$, write $\cF_i:=\partial\cF/\partial x_i$ and set 
\begin{equation}
    f_1(x_1,x_2) = \cF_1, \qquad 
    f_2(x_1,x_2) = \cF_2. 
\end{equation}
The resulting current relation is 
\begin{equation}
 \J_{\mu}
 =2(\cF_1) j_{\mu} + 4 (\cF_2) j^{\nu}\Tr(j_{\nu}j_{\mu}).
 \label{eq:current-components}
\end{equation}
This current satisfies the commutator relation~\eqref{cond3} if $\cF$ obeys the CH deformation equation~\cite{Babaei-Aghbolagh:2025hlm,Fukushima:2025tlj}
\begin{equation}
 4(\cF_1+x_1\cF_2)^2-4(2x_2-x_1^2)\cF_2^2=1 .
 \label{eq:CH}
\end{equation}

Substituting $A$ from~\eqref{eq:dress} and~\eqref{eq:ghat} into $S_{\rm CS}[A]$ and using~\eqref{eq:mixed} to integrate over $\mathbb{C}P^1$ \cite{Benini:2020skc}, we obtain the master formula~\cite{Delduc:2019whp,Fukushima:2025tlj} for the one-form~\eqref{eq:omega} 
\begin{equation}
S_{\rm CS}\big|_{\rm red}=\tfrac12\sum_{p=0,\infty}\int_\Sigma
 \Tr\!\left[\operatorname{res}_p(\omega L)\wedge g_p^{-1}\dd g_p\right]. 
 \label{eq:master}
\end{equation}
Here $\big|_{\rm red}$ denotes evaluation on the Lax connection~\eqref{eq:Lax}
with the boundary conditions~\eqref{bc1} and~\eqref{bc2}, without imposing \mbox{$F_{+-}(L)=0$}.
Since $\omega L$ is regular at $z=\pm1$ and $g_\infty=1$, only the pole at $z=0$
contributes, giving~\cite{Fukushima:2025tlj}
\begin{equation}
 S_{\rm CS}\big|_{\rm red}
   =-\tfrac14\int_\Sigma\dd^2x\,\Tr(j_+\J_-+j_-\J_+).
 \label{eq:CSred}
\end{equation}

Under the current relation~\eqref{eq:current-components}, varying the reduced CS action~\eqref{eq:CSred} with respect to $g_0$ generally fails to yield the conservation law~\eqref{cond1}. The 2D action that yields it is
\[
\int_\Sigma\dd^2x\,\cF(x_1,x_2)
\]
as shown in \cite{Fukushima:2025tlj}. The correction to the reduced
CS Lagrangian is one-half the trace of the stress tensor of this 2D theory. In the following, we will derive this term from a boundary term. 

Let us reconsider the gauge field $A$ at the zeros and poles of $\omega$ and ask whether the boundary conditions~\eqref{bc1} and~\eqref{bc2} make the CS boundary variation~\eqref{eq:bare-boundary} vanish.

With the 4D divisor constraints as shown in a separate paper \cite{future}, we find the following behaviors consistent with the CH deformations. For the zeros of $A_\pm$, the boundary conditions require both components to vanish at least to first order at $z=0$ and $z=\infty$. For their poles, the smooth transformation~\eqref{eq:dress} allows $A_\pm$ the same simple poles as $L_\pm$ at $z=\pm1$. To implement these conditions, we take each component of $A$ and its variation to be a smooth multiple of the corresponding factor in Table~\ref{tab:orders}.  

\medskip 

Under the conditions on $A$ specified in Table~\ref{tab:orders}, we now ask when the boundary term $\delta\Theta_{\rm CS}$ vanishes. The integrand of the boundary variation~\eqref{eq:bare-boundary} has at most a simple pole at each of
$z=\pm1$ and is therefore locally integrable there. We define the integral by excising disks around the singularities
and shrinking them to zero. Here we remove the open disks
$D_\epsilon(q)=\{|z-q|<\epsilon\}$ around $q=\pm1$ to obtain the domain,
\begin{equation}
 C_\epsilon:=\mathbb{C}P^1\setminus
       \bigl(D_\epsilon(+1)\cup D_\epsilon(-1)\bigr).
 \label{eq:punctured-sphere}
\end{equation}

Thus we evaluate the boundary integral~\eqref{eq:bare-boundary} over $\Sigma\times C_\epsilon$ and take the limit $\epsilon\to0$. Integrating by parts at fixed $\epsilon$ gives
\begin{equation}
\begin{aligned}
 \delta\Theta_{\rm CS}
 =\frac{i}{4\pi}\lim_{\epsilon\to0}\Bigg[
 &-\int_{\Sigma\times C_\epsilon}\dd\omega\wedge\Tr(A\wedge\delta A)\\
 &+\int_{\Sigma\times\partial C_\epsilon}\omega\wedge\Tr(A\wedge\delta A)\Bigg].
\end{aligned}
\label{eq:boundary-parts}
\end{equation}
\begin{table}[!t]
\caption{Local factors for $A$ and $\delta A$. 
}
\label{tab:orders}
\begin{ruledtabular}
\begin{tabular}{lccc}
Point & $A_+$ & $A_-$ & $A_{\bar z}$ \\
\hline
$z=0$ & $z$ & $z^2$ & $z^2$ \\
$z=\infty$ & $(1/z)^2$ & $1/z$ & $(1/z)^2$ \\
$z=q,\ q=\pm1$ & $(z-q)^{-1}$ & $(z-q)^{-1}$ & $(z-q)$ \\
\end{tabular}
\end{ruledtabular}
\end{table}
The usual boundary equation of motion in 4D CS theory requires the $\dd\omega$ term in the boundary variation~\eqref{eq:boundary-parts} to vanish~\cite{Delduc:2019whp}. The zeros of $A_\pm$ in Table~\ref{tab:orders} already ensure that this condition holds.

In the second term, the two circles of $\partial C_\epsilon$ give contour integrals around $z=+1$ and $z=-1$. In the limit $\epsilon\to0$, only the residues contribute.
Denoting the pole coefficients of $A_\pm$ by
\begin{equation}
 R_\pm^{(q)}:=[(z-q)A_\pm]_{z=q},\qquad q=\pm1,
 \label{eq:A-pole-coefficients}
\end{equation}
we obtain
\begin{equation}
 \delta\Theta_{\rm CS}
 =\tfrac12\sum_{q=\pm1}q\int_\Sigma\dd^2x\,
 \Tr\!\left(R_+^{(q)}\delta R_-^{(q)}-R_-^{(q)}\delta R_+^{(q)}\right).
 \label{eq:bare-pole-variation}
\end{equation}
While this vanishes under the Lax ansatz of \cite{Delduc:2019whp}, it does not vanish for CH-deformed systems.

Adding a boundary term to the 4D CS action is therefore required to cancel this contribution and realize CH-deformed theories.
To identify an appropriate boundary term, we need to rewrite $\delta\Theta_{\rm CS}$ in (\ref{eq:bare-pole-variation}) in a form that makes its physical meaning clearer. 

For this purpose, let us introduce boundary currents that reduce to the two currents in the Lax connection~\eqref{eq:Lax}. Set $g_q:=\hat g|_{z=q}$. Since $\hat g$ is smooth, the formal gauge transformation~\eqref{eq:dress} gives 
\[
[(z-q)L_\pm]_{z=q}=g_q^{-1}R_\pm^{(q)}g_q
\] 
off shell, before the bulk equation~\eqref{eq:mixed} is imposed. Then, we can define the following currents: 
\begin{align}
j_\pm^\partial&{}:=-\sum_{q=\pm1}q\,g_q^{-1}R_\pm^{(q)}g_q,
 \label{eq:boundary-j}\\
 \J_\pm^\partial &{}:=\mp\sum_{q=\pm1}g_q^{-1}R_\pm^{(q)}g_q.
 \label{eq:boundary-currents}
\end{align}
In the residue formula~\eqref{eq:bare-pole-variation}, $R_\pm^{(q)}$ can be expressed in terms of the boundary currents and $g_q$. Varying both the currents and $g_q$ gives
\begin{equation}
 \begin{aligned}
 \delta\Theta_{\rm CS}
 &=\tfrac14\int_\Sigma\dd^2x\,
 \Tr\!\Big(\J^\partial_-\delta j^\partial_+
           +\J^\partial_+\delta j^\partial_-\\[-2pt]
 &\hspace{5em}{}-j^\partial_+\delta\J^\partial_-
                -j^\partial_-\delta\J^\partial_+\Big)\\
 &\quad-\tfrac14\sum_{q=\pm1}q\int_\Sigma\dd^2x\,
 \Tr\!\Big(g_q^{-1}\delta g_q\\[-2pt]
 &\hspace{5em}{}\times[j^\partial_++q\J^\partial_+,\,
                         j^\partial_--q\J^\partial_-]\Big).
 \end{aligned}
 \label{eq:bare-current-variation}
\end{equation}

By evaluating the pole coefficients in (\ref{eq:boundary-j}) and (\ref{eq:boundary-currents})
for the reduced Lax connection~\eqref{eq:Lax}, the boundary currents are identified with 2D currents as follows: 
\begin{equation}
 j_\pm^\partial\big|_{\rm red}=j_\pm,\qquad
 \J_\pm^\partial\big|_{\rm red}=\J_\pm.
 \label{eq:current-identification}
\end{equation}

Since $\delta j^\partial_\pm$ and $\delta\J^\partial_\pm$ are independent of one another and of $\delta g_q$, their coefficients in \eqref{eq:bare-current-variation} must vanish separately. This gives
$j^\partial_\pm=\J^\partial_\pm=0$ and hence $L_\pm=0$ upon reduction. Constraining the current variations can admit a nontrivial Lax connection. For a general CH deformation, the bare boundary equation still fails for variations that preserve the current relation~\eqref{eq:current-components}. 

\begin{table*}[t]
\caption{4D boundary densities for PCM and its integrable deformations. The initial data and Lagrangians follow \cite{Fukushima:2025tlj}. The last two columns give the density before and after imposing the current relation, with $u^\partial,v^\partial$ evaluated on the boundary currents.
Here, $\lambda$ and $\gamma$ control the $\TT$ and root-$\TT$ deformations, respectively.
We use $s:=\sqrt{1+2\lambda\tau}$, $s_\gamma:=\sqrt{1+2\lambda e^\gamma\tau}$,
and $h:=1-\lambda\tau$. For the logarithmic model,
$h=2(1-\lambda v^\partial)/(1+\sqrt{1+4\lambda u^\partial(1-\lambda v^\partial)})$.}
\label{tab:models}
\begin{ruledtabular}
\begin{tabular}{lccc}
Model & CH data $\ell(\tau)$ & Boundary density $B_{\cF}[A]$ & $B_{\cF}|_{\BC}$ \\
\hline
PCM & $\tau$ & $\Cp+v^\partial-u^\partial$ & $0$ \\
Root $\TT$ & $e^\gamma\tau$ & $\Cp+e^\gamma v^\partial-e^{-\gamma}u^\partial$ & $0$ \\
$\TT$ & $(s-1)/\lambda$
 & $\Cp+\big(\sqrt{(1-2\lambda u^\partial)(1+2\lambda v^\partial)}-1\big)/\lambda$
 & $(s-1)^2/(2\lambda s)$ \\
$\TT$ + Root $\TT$ & $(s_\gamma-1)/\lambda$
 & $\Cp+\big(\sqrt{(1-2\lambda e^{-\gamma}u^\partial)(1+2\lambda e^\gamma v^\partial)}-1\big)/\lambda$
 & $(s_\gamma-1)^2/(2\lambda s_\gamma)$ \\
Logarithmic & $-(\log h)/\lambda$ & $\Cp-(\log h)/\lambda-2u^\partial h$
 & $(1-h^{-1}-\log h)/\lambda$ \\
\end{tabular}
\end{ruledtabular}
\end{table*}

Thus, it is necessary to add a boundary term to the CS action to admit the CH Lax connection~\eqref{eq:Lax}. We choose this term so that independent variations of the pole coefficients $R_\pm^{(q)}$ yield the current relation~\eqref{eq:current-components}. To leave $j^\partial$ free, we cancel the $\delta\J^\partial$ coefficient in~\eqref{eq:bare-current-variation} identically.
A boundary density algebraic in the currents must then equal
\begin{equation}
 \Cp:=\tfrac14\Tr(j_+^\partial\J_-^\partial+j_-^\partial\J_+^\partial),
 \label{eq:C}
\end{equation}
up to an arbitrary function of $j_\pm^\partial$. We take this function
to be $\cF(x_1^\partial,x_2^\partial)$, where $\cF$ is smooth and $x_i^\partial$ are the Lorentz invariants~\eqref{eq:x1}
and~\eqref{eq:x2} evaluated with $j_\pm^\partial$.
The resulting action is given by 
\begin{subequations}\label{eq:total-action}
\begin{align}
 S_{\rm tot}^{\cF}[A]&:=S_{\rm CS}[A]+\int_\Sigma\dd^2x\,B_{\cF}[A],
 \label{eq:action}\\
 B_{\cF}[A]&:=\cF(x_1^\partial,x_2^\partial)+\Cp .
 \label{eq:B}
\end{align}
\end{subequations}
The boundary density couples the pole coefficients at the two
spectral points $z=\pm1$ at the same $x\in\Sigma$. In the bilinear term, $\Cp$ can be rewritten as 
\[
 \Cp=-\tfrac12\sum_{q=\pm1}q\,
 \Tr\!\left[(g_q^{-1}R_+^{(q)}g_q)
             (g_{-q}^{-1}R_-^{(-q)}g_{-q})\right].
\] 

A variation of $\mathcal F$ is evaluated as 
\begin{equation}
 \delta\cF(x_1^\partial,x_2^\partial)
 =-\tfrac12\Tr\!\left(\J^\partial_{\cF,-}\,\delta j_+^\partial
                     +\J^\partial_{\cF,+}\,\delta j_-^\partial\right),
 \label{eq:dF}
\end{equation}
where $\J^\partial_{\cF,\pm}$ is the current~\eqref{eq:current-components} evaluated at $j_\pm^\partial,x_i^\partial$. The variation of $\Cp$ cancels the $\delta\J^\partial$ terms in~\eqref{eq:bare-current-variation}. Thus, for the full action~\eqref{eq:total-action}, we obtain the following expression:  
\begin{equation}
\begin{aligned}
 \delta\Theta_{\rm tot}
 &:=\delta\Theta_{\rm CS}+\int_\Sigma\dd^2x\,\delta B_{\cF}[A]\\
 &=\tfrac12\!\int_\Sigma\dd^2x\,
 \Tr\!\Big[(\J^\partial_--\J^\partial_{\cF,-})\delta j^\partial_+\\[-2pt]
 &\hspace{5em}{}+(\J^\partial_+-\J^\partial_{\cF,+})\delta j^\partial_-\Big]\\
 &\quad-\tfrac14\sum_{q=\pm1}q\int_\Sigma\dd^2x\,
 \Tr\!\Big(g_q^{-1}\delta g_q\\[-2pt]
 &\hspace{5em}{}\times[j^\partial_++q\J^\partial_+,\,
                       j^\partial_--q\J^\partial_-]\Big).
\end{aligned}
\label{eq:theta}
\end{equation}
By requiring this boundary variation to vanish for arbitrary $\delta j_\pm^\partial$, we obtain the following condition, 
\begin{equation}
 \mathfrak J^\partial_\pm=\mathfrak J^\partial_{\mathcal F,\pm},
 \label{eq:BC}
\end{equation}
which reproduces the CH current relation~\eqref{eq:current-components} under~\eqref{eq:current-identification}. Unlike the $\delta j_\pm^\partial$ terms, the remaining $g_q^{-1}\delta g_q$ terms in~\eqref{eq:theta} receive bulk $\delta A_{\bar z}$ contributions away from $z=\pm 1$ via~\eqref{eq:ghat}, so they may modify the bulk equations of motion and would thereby alter the flatness condition $F_{+-}(L)=0$. To avoid spoiling the bulk dynamics, these terms must vanish. By using~\eqref{eq:BC}, the commutator at $q=\pm 1$ is evaluated as 
\begin{equation}
 \begin{aligned}
 [j^\partial_++q\mathfrak J^\partial_+,\,j^\partial_--q\mathfrak J^\partial_-]
 &=\Bigl[1-4(\mathcal F_1+x_1^\partial\mathcal F_2)^2\\
 &\quad+4\bigl(2x_2^\partial-(x_1^\partial)^2\bigr)\mathcal F_2^2\Bigr]
 [j_+^\partial,j_-^\partial],
 \end{aligned}
 \label{eq:pole-commutator}
\end{equation}
which vanishes upon imposing the CH deformation equation~\eqref{eq:CH}. Thus, these $g_q^{-1}\delta g_q$ terms drop out, leaving the bulk dynamics intact.

\letterheading{Reduction to 2D action}
Since we have obtained the current relation and imposed the CH deformation equation, let us now reduce the full action~\eqref{eq:total-action} by using the Lax connection~\eqref{eq:Lax}, which solves the bulk equation~\eqref{eq:mixed} with the stated boundary conditions. For the CS action (\ref{eq:bare}), the master formula~\eqref{eq:master} gives the reduced action~\eqref{eq:CSred}. Under the current identification~\eqref{eq:current-identification}, the bilinear~\eqref{eq:C} cancels the reduced CS density,
leaving 
\begin{equation}
 S_{\rm tot}^{\cF}\big|_{\rm red}=S_{\rm 2d}[g_0]
   :=\int_\Sigma\dd^2x\,\cF(x_1,x_2).
 \label{eq:reduced}
\end{equation}
This reproduces the CH action of~\cite{Fukushima:2025tlj}. Varying the reduced action \eqref{eq:reduced} with respect to $g_0$ gives 
\[
\partial_+\J_{\cF,-}+\partial_-\J_{\cF,+}=0.
\] 
With the current relation \eqref{eq:current-components} and the CH deformation equation \eqref{eq:CH}, this conservation law is equivalent to the flatness condition of the Lax connection \eqref{eq:Lax}.

By imposing the current relation \eqref{eq:BC}, we obtain
\begin{equation}
 \begin{aligned}
 B_{\cF}[A]\big|_{\BC}
 &=\left.(\cF-x_1\cF_1-2x_2\cF_2)\right|_{x_i=x_i^\partial}\\
 &=\left.\tfrac12 T^\mu{}_{\mu}\right|_{x_i=x_i^\partial},
 \end{aligned}
 \label{eq:trace}
\end{equation}
where $T_{\mu\nu}$ is the stress tensor of the 2D action \eqref{eq:reduced}. By adding this boundary term to the reduced CS action~\eqref{eq:CSred}, the CH action~\eqref{eq:reduced} is obtained, as found in \cite{Fukushima:2025tlj}.

\letterheading{Boundary density in terms of CH initial data}
The initial data for the CH deformation equation determine the boundary density through a single function $\ell$. In the variables \cite{Babaei-Aghbolagh:2025hlm}
\begin{equation}
 u:=\frac{\sqrt{2x_2-x_1^2}-x_1}{4},\quad
 v:=\frac{\sqrt{2x_2-x_1^2}+x_1}{4},
 \label{eq:ch-variables}
\end{equation}
the CH deformation equation~\eqref{eq:CH} leads to 
\begin{equation}
 (\partial_u\cF)(\partial_v\cF)=-1 .
 \label{eq:ch-uv}
\end{equation}
The general solution to (\ref{eq:ch-uv}) was found by Courant and Hilbert \cite{CH}. For smooth initial data $\cF(0,v)=\ell(v)$ with $\ell'\ne0$, the solution is given by
\begin{equation}
\cF(u,v)=\ell(\tau)-\frac{2u}{\ell'(\tau)}, \quad 
 v=\tau-\frac{u}{[\ell'(\tau)]^2}.
 \label{eq:ch-characteristic}
\end{equation}
The second relation determines $\tau(u,v)$ on each locally invertible branch.

Write $u^\partial,v^\partial$ for the variables~\eqref{eq:ch-variables} evaluated on $x_i^\partial$, and set $\tau=\tau(u^\partial,v^\partial)$. By substituting the solution into the boundary density~\eqref{eq:B} and the trace identity~\eqref{eq:trace}, its values before and after imposing the current relation~\eqref{eq:BC} are evaluated as  
\begin{align}
 B_{\cF}[A]&=\Cp+\ell(\tau)-\frac{2u^\partial}{\ell'(\tau)},
 \label{eq:ell-density}\\
 B_{\cF}[A]\big|_{\BC}&=\ell(\tau)-\tau\ell'(\tau).
 \label{eq:ell-density-bc}
\end{align}

Let us now use the auxiliary scalar formulation proposed by Russo and Townsend~\cite{Russo:2024ptw,Russo:2025simplified}. It has been applied to 2D sigma models in \cite{Babaei:2025unify}. The 2D Lagrangian $\cF(u,v)$ is the stationary value of
\[
L_{\rm aCH}[y] := y\,v - \frac{u}{y} - \Omega(y)
\]
with respect to an auxiliary scalar $y$. On a branch where $\ell''(\tau)\ne0$, its potential is the Legendre transform 
\[
\Omega(y):=y\tau-\ell(\tau),
\]
with $y=\ell'(\tau)$.
Since $\Omega'(y)=\tau$, the equation for $y$, $\Omega'(y)=v+u/y^2$, reproduces the characteristic relation in~\eqref{eq:ch-characteristic}. At this stationary point, the boundary density~\eqref{eq:ell-density-bc} is given by
\begin{equation}
 B_{\cF}[A]\big|_{\BC}=-\Omega(y),\qquad
 y=\ell'\!\left(\tau(u^\partial,v^\partial)\right).
 \label{eq:potential}
\end{equation}
The same potential $\Omega(y)$ enters the gravitational realization of CH deformations~\cite{Fukushima:2026gravity} (for further extensions, see \cite{Babaei-Aghbolagh:2026svx}). For a related auxiliary metric formulation, see \cite{Baglioni:2026metric}. 

Table~\ref{tab:models} gives five examples of choices of $\ell$ and the corresponding boundary densities before and after imposing the current relation~\eqref{eq:BC}. For the undeformed PCM and its root-$\TT$ deformation, $\ell$ is proportional to $\tau$, so the boundary term vanishes by~\eqref{eq:ell-density-bc}. For variations restricted to this relation, $\delta B_{\cF}|_{\BC}=0$. Together with $\delta\Theta_{\rm tot}=0$ from~\eqref{eq:theta}, this implies $\delta\Theta_{\rm CS}|_{\BC}=0$.    
For $\TT$, $\TT$ + Root $\TT$, and logarithmic deformations, $B_{\cF}|_{\BC}$ depends nontrivially on the boundary currents, and the boundary term is required to recover the corresponding 2D action.

\letterheading{Summary and Discussion}
In summary, the boundary term $\Cp$ governs the entire mechanism: its variation cancels the $\delta\J_\pm^\partial$ terms in $\delta\Theta_{\rm CS}$, and varying $j_\pm^\partial$ yields the current relation~\eqref{eq:BC}. Once this relation is imposed, the CH deformation equation eliminates the $g_q^{-1}\delta g_q$ term in~\eqref{eq:theta}, preserving bulk flatness. Upon reduction, the same $\Cp$ cancels the CS density in the master formula, leaving $\cF(x_1,x_2)$ as the 2D Lagrangian.

The restricted density~\eqref{eq:potential} connects our construction
to auxiliary-field 4D CS theory~\cite{FukushimaYoshida:AFCST}
and related auxiliary-field sigma models~\cite{FerkoSmith:2024AFSM}
(see also \cite{Bielli:2024dual,Bielli:2024spin,Bielli:2024YB,
Bielli:2024space,Bielli:2025flows,Ferko:2025soliton,
Bielli:2026yangian,Bielli:2026BM,Baglioni:2025aux}).
This suggests a relation between boundary-term 4D CS theory and
its auxiliary-field counterpart, which remains to be established
in~\cite{future}. Although the full boundary density $B_{\cF}$
couples the pole data at $z=\pm1$ and is nonlocal on $\mathbb{C}P^1$, 
which seems at first sight to obstruct this comparison, it poses
no obstruction in principle. Unifying these two 4D CS formulations
will complete a 4D CS framework for stress-tensor-driven
deformations.

\begin{acknowledgments}
\textit{Acknowledgments}---This work was supported by the Asahipen \mbox{Hikari} Foundation and the Daiwa Anglo-Japanese Foundation. J.~T. was supported by JSPS KAKENHI Grant No.~JP22H05115. K.~Y. was supported in part by JSPS KAKENHI Grants No.~JP22H05115 and No.~JP25K07313.
\end{acknowledgments}

\bibliography{CH_4dCS_refs}

\end{document}